\documentclass[conference, letterpaper]{IEEEtran}
\IEEEoverridecommandlockouts
\usepackage{cite}
\usepackage{amsmath,amssymb,amsfonts}
\usepackage{algorithmic}
\usepackage{graphicx}
\usepackage{textcomp}
\usepackage{xcolor}
\usepackage{subcaption}
\usepackage{booktabs}
\usepackage{float}
\usepackage[colorlinks=true, urlcolor=blue, linkcolor=blue, citecolor=blue]{hyperref}

\def\BibTeX{{\rm B\kern-.05em{\sc i\kern-.025em b}\kern-.08em
    T\kern-.24em\lower.7ex\hbox{E}\kern-.125emX}}

\newcommand{\CLASSINPUTtoptextmargin}{0.75in}
\begin{document}

\title{GreenEdge: A Modular Platform for Environmental Data Collection and NDVI Edge Inferencing}

\author{
\IEEEauthorblockN{Parikshit Singh Rathore\IEEEauthorrefmark{1},
Simone Mora\IEEEauthorrefmark{2}\IEEEauthorrefmark{3}, and
Punit Rathore\IEEEauthorrefmark{1}}
\vspace{0.8em} 
\IEEEauthorblockA{\IEEEauthorrefmark{1}\textit{Robert Bosch Centre for Cyber-Physical Systems (RBCCPS) \&} \\
\textit{Centre for Infrastructure, Sustainable Transportation and Urban Planning (CiSTUP)} \\
\textit{Indian Institute of Science}, Bengaluru, India \\
\{parikshits, prathore\}@iisc.ac.in}
\IEEEauthorblockA{\IEEEauthorrefmark{2}\textit{Senseable City Lab, Massachusetts Institute of Technology}, Cambridge, MA, USA}
\IEEEauthorblockA{\IEEEauthorrefmark{3}\textit{Dept. of Computer Science, Norwegian University of Science and Technology}, Trondheim, Norway \\
moras@mit.edu}
}

\maketitle

\begin{abstract}
The Normalized Difference Vegetation Index (NDVI) is widely used to assess vegetation density and health, often in combination with environmental parameters such as ambient temperature and air quality. However, developing scalable, ground-based NDVI sensing systems remains challenging due to the integration of multispectral cameras and visual AI pipelines on resource-constrained hardware. This paper presents GreenEdge, an open-source IoT platform for environmental data collection and on-device AI inference designed for edge deployment. GreenEdge supports both CPU- and NPU-based execution pipelines and provides hardware abstraction layers for integrating multispectral cameras and heterogeneous IoT sensors. We evaluate the system on low-cost computing hardware with and without NPU acceleration, comparing semantic segmentation models across different resolutions and deployment configurations.

In 60-minute continuous stress tests, all evaluated CPU- and NPU-based single- and dual-camera configurations completed sustained operation without process failure. The NPU dual-camera configuration achieved the highest aggregate throughput of 9.79 FPS, while exposing increased latency and transient queue and memory pressure under the highest processing load. Target-domain evaluation further shows that improved vegetation localization corresponds to reduced spatial error in the derived NDVI representation. These results demonstrate the feasibility of real-time, ground-based vegetation segmentation and NDVI estimation on low-cost hardware while characterizing the computational and system-level trade-offs associated with multi-camera deployment.
\footnote{Code: \url{https://github.com/MIT-Senseable-City-Lab/greenery-scanner-2026}}

\end{abstract}


\begin{figure*}
    \centering
    \includegraphics[width=\textwidth, keepaspectratio]{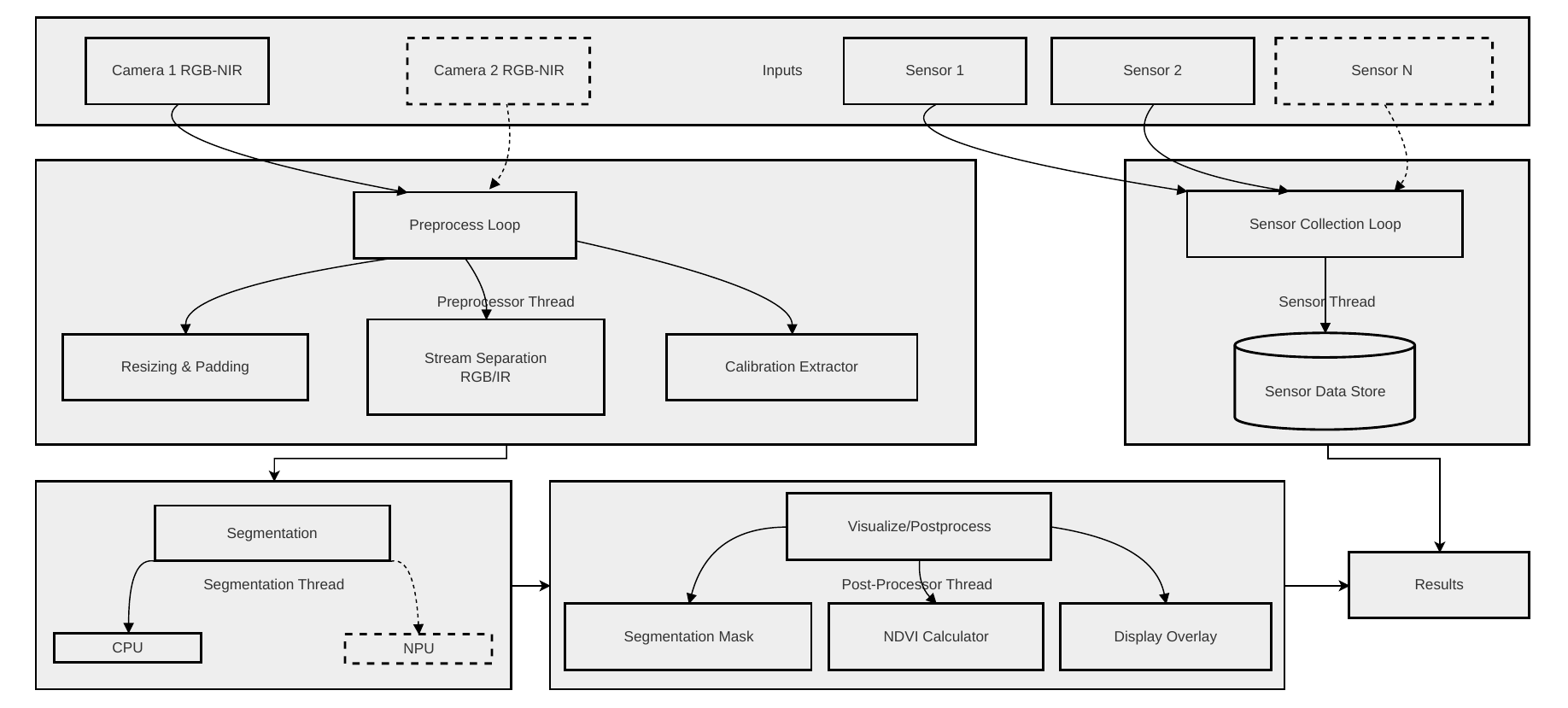}
    \caption{Information flow of the GreenEdge pipeline}
    \label{fig:flowchart}
\end{figure*}

\section{Introduction}

The \emph{Normalized Vegetation Difference Index (NDVI)} is a key indicator to assess the density and health of vegetation \cite{Xue2017}, with applications in precision agriculture, forestry management, climate and environmental sciences; for a review see \cite{Gupta2024}. NDVI leverages a characteristic spectral behavior of vegetation, which strongly absorbs visible red light while reflecting a large portion of near-infrared (NIR) radiation due to the internal structure of plant leaves \cite{Knipling1970}. NDVI values typically range from -1 to 1. A value increase over time may indicate denser and healthier vegetation; while a decrease may be linked to a loss photosynthetic activity (e.g. due to pest or droughts). 

Independently from the deployment mode, sensing apparatus to compute the NDVI indicator rely on three parts: (i) a multispectral camera capable to cover at least the Red (600-750nm) and NIR (750-1000nm) bands, (ii) a manual or a autonomous method to isolate vegetation pixels (vegetation masking), (iii) the computation of the NDVI from the masked pixels. Additionally, sensing systems may also include: (i) a geo-location and time-stamping device, (ii) a calibration process, (iii) environmental sensors such as temperature, relative humidity and air quality. 

It is inherently complex to develop such systems. Despite the growing importance of hyperlocal environmental monitoring, existing NDVI systems often suffer from limitations in operational scalability, deployment cost, temporal resolution, or dependence on cloud-based processing pipelines. Recent advances in embedded AI and edge computing open new opportunities for real-time, autonomous vegetation sensing using low-cost hardware platforms deployed directly in urban environments. However, the development of such systems remains technically challenging due to the need to integrate multispectral sensing, vegetation masking, hardware abstraction, geo-referenced data acquisition, and efficient on-device processing under constrained computational resources.

To address these challenges, this paper presents GreenEdge (GE), an open-source, edgeAI library designed for real-time NDVI computation on resource-constrained devices. GE provides a modular framework for multispectral image acquisition, vegetation masking, NDVI computation, and sensor integration, enabling scalable, deployable vegetation-sensing systems for environmental monitoring applications. Developers can integrate GE into their own projects using the provided APIs and examples. GreenEdge is released open source under the MIT license [link omitted for blind review]. 

The main contributions of this work are as follows:
\begin{itemize}
    \item a modular library to collect NDVI and environmental data with on-device inferencing
    \item the library evaluated on a complete end-to-end, hardware-software synergic system, showing a comprehensive comparison with and without accelerator and system performance
    \item a systematic feasibility analysis of the semantic segmentation models with real-time performance
    \item the library evaluated on two target-domain datasets using both conventional segmentation and NDVI-aware metrics.
\end{itemize}

\section{Background}

Traditionally, NDVI analysis relied on remote sensing approaches \cite{Huang2021,Yan2025}. While these approaches allow for large spatial coverage, they usually come with cost-resolution trade-offs. While weekly NDVI data at a 10-30 meter per pixel resolution are usually available free of charge (e.g. from Landsat 8 and Sentinel-2 satellite constellations), achieving meter and sub-meter spatial resolution or more frequent revisit times leads to high cost for image acquisition (e.g. from Commercial sub-orbital constellation), or operative costs (flying aircraft or drones). Ground-based sensors also exist, either using handheld multispectral cameras during visual inspections \cite{ERLANDSSON2023101233} or with sensors mounted on vehicles \cite{10529969} or robotic platforms \cite{ndviSensorConstruction}. Compared to remote sensing methods, ground-based ones have a bottom-up point of view that makes them more suitable in highly heterogeneous urban environment where occlusions posed by gray structures makes high spatial resolutions needed; and city-wide no-fly zones for drones often occur \cite{Li2024}. Recently, low-cost approaches have also been developed \cite{stamford2023development,macagga2025new,sensors-20-03208-v2,singh2016hand}. Yet none of the work reviewed relies on a IoT+edgeAI paradigm. 

Indeed, while estimating NDVI, once information from Red and NIR pixels is available only relies on a simple algebraic expression, segmenting images to mask pixels only containing vegetation can be demanding for IoT devices.

While existing literature offers robust methods for quantifying urban greenery, these approaches often face limitations in real-time deployment and dynamic monitoring. GIS-based tools utilizing reverse viewshed analysis \cite{CIMBUROVA2022104395} provide valuable spatial metrics but heavily rely on static, pre-compiled 3D city models that fail to capture immediate environmental changes. Similarly, frameworks like Treepedia 2.0 \cite{Cai_2018} successfully extract the Green View Index from street-level imagery, yet their dependence on third-party databases (e.g., Google Street View) limits temporal resolution to the infrequent update cycles of mapping vehicles. Satellite-based mapping, such as the domain adaptation technique proposed by Shi et al. \cite{essd-15-555-2023}, achieves impressive scale with 1-meter-resolution imagery. However, the top-down perspective fundamentally obscures under-canopy vegetation and vertical greenery visible from a human viewpoint. Consequently, there remains a critical gap for a localized, continuous monitoring solution. To address these limitations, our approach shifts the computational workload to edge devices, facilitating immediate, drive-by data acquisition with a wide-area view to evaluate dynamic street-level greenery without relying on delayed or static datasets. 


\begin{figure*}[htbp]
    \centering
    \includegraphics[width=\textwidth]{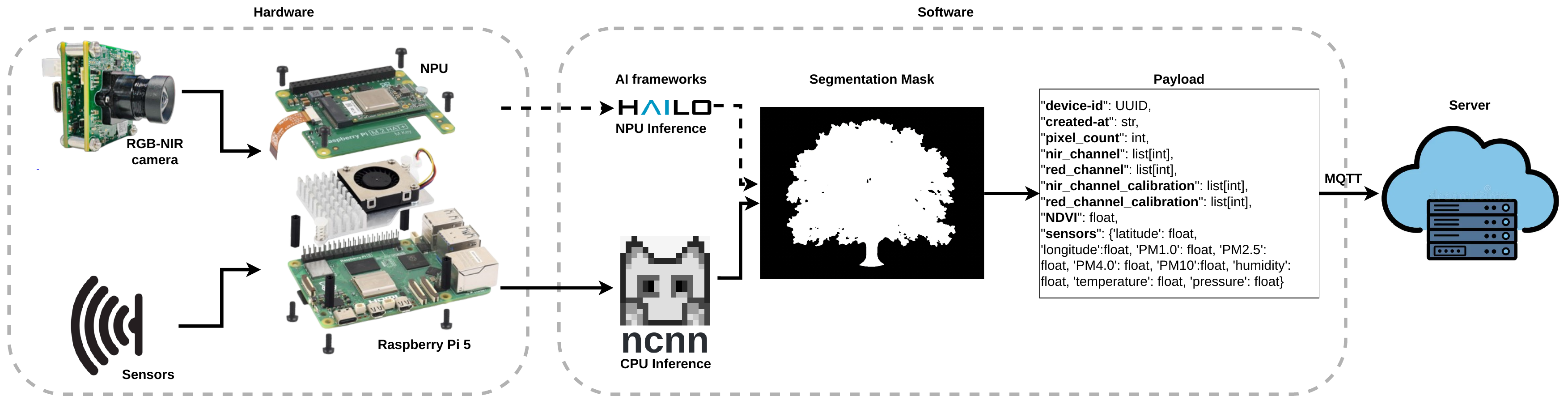}
    \caption{Architecture of the greenery scanner device with the complete workflow}
    \label{fig:my_pdf}
\end{figure*}

\section{GreenEdge library}

\subsection{Design}

Figure \ref{fig:flowchart} provides a comprehensive overview of the framework from hardware components to software analysis within the system. The process begins with acquiring images using a low-cost multispectral camera, which captures both RGB (Red, Green, Blue) and NIR (Near-Infrared) input frames. These captured images undergo an essential pre-processing stage to ensure data quality and consistency. Subsequently, the preprocessed frames are fed into an AI framework, with optional computational accelerator. The AI framework generates a greenery mask, which is then processed with the Normalized Difference Vegetation Index (NDVI) function to derive precise NDVI values that reflect the health and density of vegetation in the captured scene. In the final step, the calculated NDVI values, along with supplementary sensor readings, are transmitted to a central server using the MQTT protocol. This integrated approach facilitates robust data analysis.

\subsection{Image Capturing and Preprocessing}
A dedicated background thread continuously reads camera frames at 15 frames per second, operating synchronously in dual-camera mode. To process multiplexed RGB and infrared (IR) streams, a vectorized function separates the streams using byte interleaving offsets. These frames are immediately resized to predefined resolutions: low (640x480), medium (1024x512), or high (1920x1024). Corrupted or missing frames are replaced with black frames to preserve pipeline stability. Extracted RGB frames are formatted according to the requirements of the target hardware, either central processing unit (CPU) or neural processing unit (NPU). For NPU processing, images are padded with gray pixels (114, 114, 114) to achieve the required $1920\times1024$ input shape while strictly maintaining the original aspect ratio. For CPU processing, images are converted into an ncnn matrix array, mapped from BGR to RGB, and normalized using standard PyTorch ImageNet mean and standard deviation values to ensure model compatibility and prediction accuracy.

\subsection{Semantic Segmentation}
Semantic segmentation is applied to RGB images using hardware-specific models trained on the Cityscapes dataset \cite{cordts2016cityscapes}. Cityscapes provides an ideal egocentric perspective, and we utilize its standard 19-class evaluation, which includes our primary target: vegetation. For NPU execution (Hailo-AI), we deploy pre-trained \emph{Short-Term Dense Concatenate Network 1 (STDC1)} \cite{fan2021rethinking} and \emph{FCN8-ResNet18} \cite{zagoruyko2016wide} models from the Hailo-AI zoo, which balance real-time edge efficiency with robust feature extraction. For CPU deployment via NCNN, we implement the highly efficient \emph{Lite Reduced Atrous Spatial Pyramid Pooling (LRASPP)} model using a pre-trained MobileNetV3-Large backbone \cite{howard2019searching}. LRASPP was custom-trained on a dual RTX 4090 system for 30 epochs using $768 \times 768$ image crops. Training employed stochastic gradient descent (SGD) with a momentum of 0.9, weight decay of $1 \times 10^{-4}$, a mini-batch size of 8 per GPU, and a polynomial learning rate scheduler with a base learning rate of $\eta = 0.01$.

\subsection{NDVI calculation}
Prior to calculating the Normalized Difference Vegetation Index (NDVI), the inference map generated by the segmentation model is colorized. This process specifically targets class ID 8, designated as the vegetation class in the Cityscapes dataset convention, thereby ensuring that only relevant vegetation areas are identified. A binary boolean mask is then generated to filter out the vegetation objects within the scene. To improve the reliability and relevance of the analysis, an area threshold is applied to systematically exclude vegetation patches that are too small to contribute meaningfully to the overall assessment. The resulting boolean mask acts as a filter, enabling precise extraction of vegetation pixels from both the red and near-infrared (NIR) channels of the original image. For each pixel identified as vegetation, an NDVI value is computed to reflect the vegetation's relative health and density. These pixel-wise NDVI values are then averaged to obtain a single representative NDVI for the entire frame. This systematic approach ensures accuracy in vegetation assessment and provides a robust metric for monitoring environmental conditions. 

\subsection{Telemetry Sensors}
The system initializes three specialized hardware components for NDVI-complementary environmental monitoring: a GPS module for spatial mapping, a Sensirion sensor for air quality (PM1.0, PM2.5, PM4.0, PM10), and a BME280 sensor for meteorological data (temperature, pressure, humidity). During operation, parallel threads manage NDVI inference and continuous sensor data acquisition, synchronizing both data streams at every frame. All sensors are sampled at a 1 Hz frequency. This rate optimally balances data granularity with storage efficiency, effectively capturing ambient fluctuations and providing sufficient spatial resolution for GPS route mapping without causing excessive data accumulation.





     

\begin{figure}[htbp]
\vspace*{0.10in}
    \centering
    \begin{subfigure}[b]{0.8\columnwidth}
        \centering
        \includegraphics[width=\columnwidth]{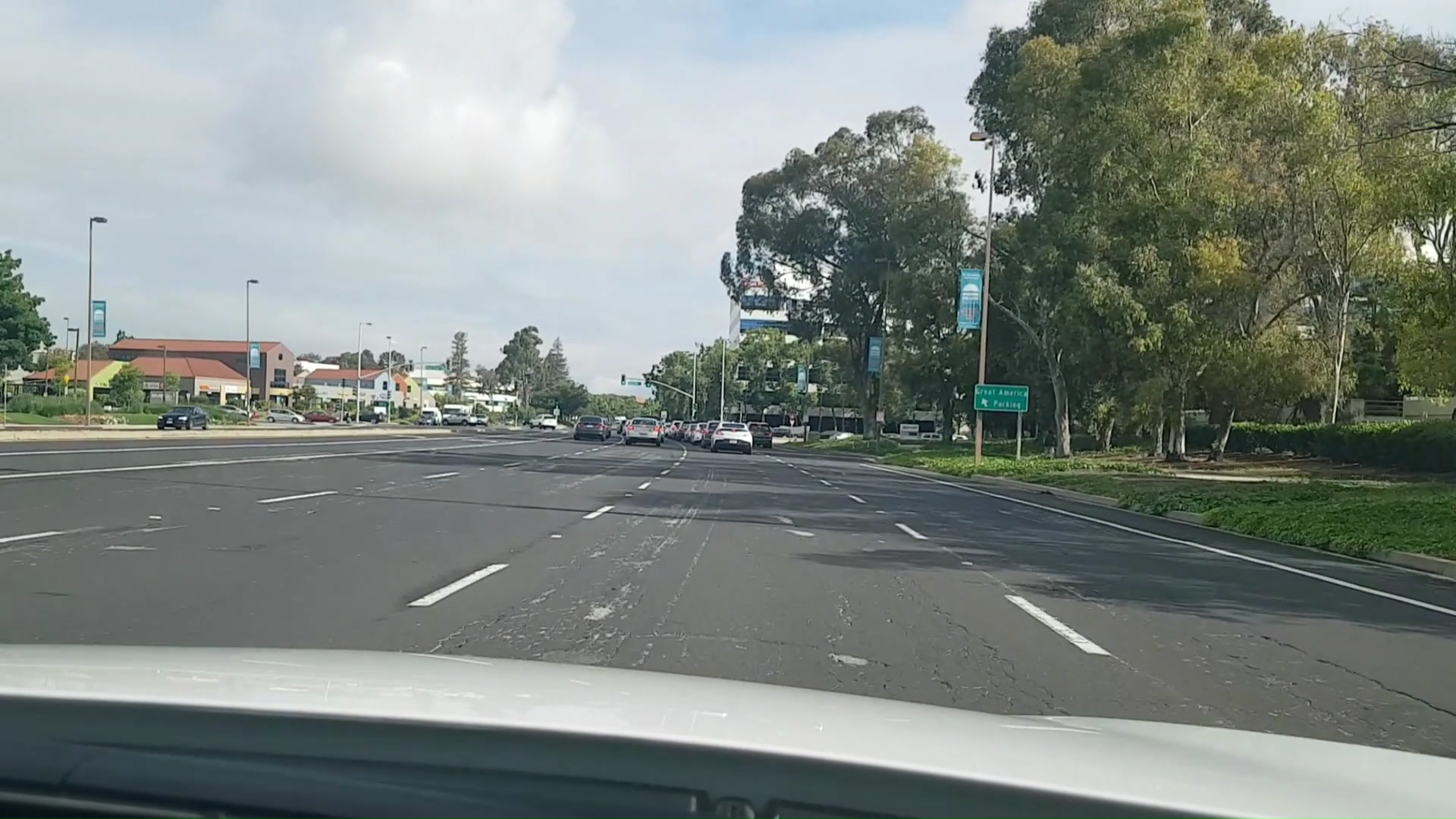} 
        \caption{Reference Image}
        \label{fig:gt}
    \end{subfigure}
    
    \vspace{1.5em} 
    
    \begin{subfigure}[b]{0.48\columnwidth}
        \centering
        \includegraphics[width=\columnwidth]{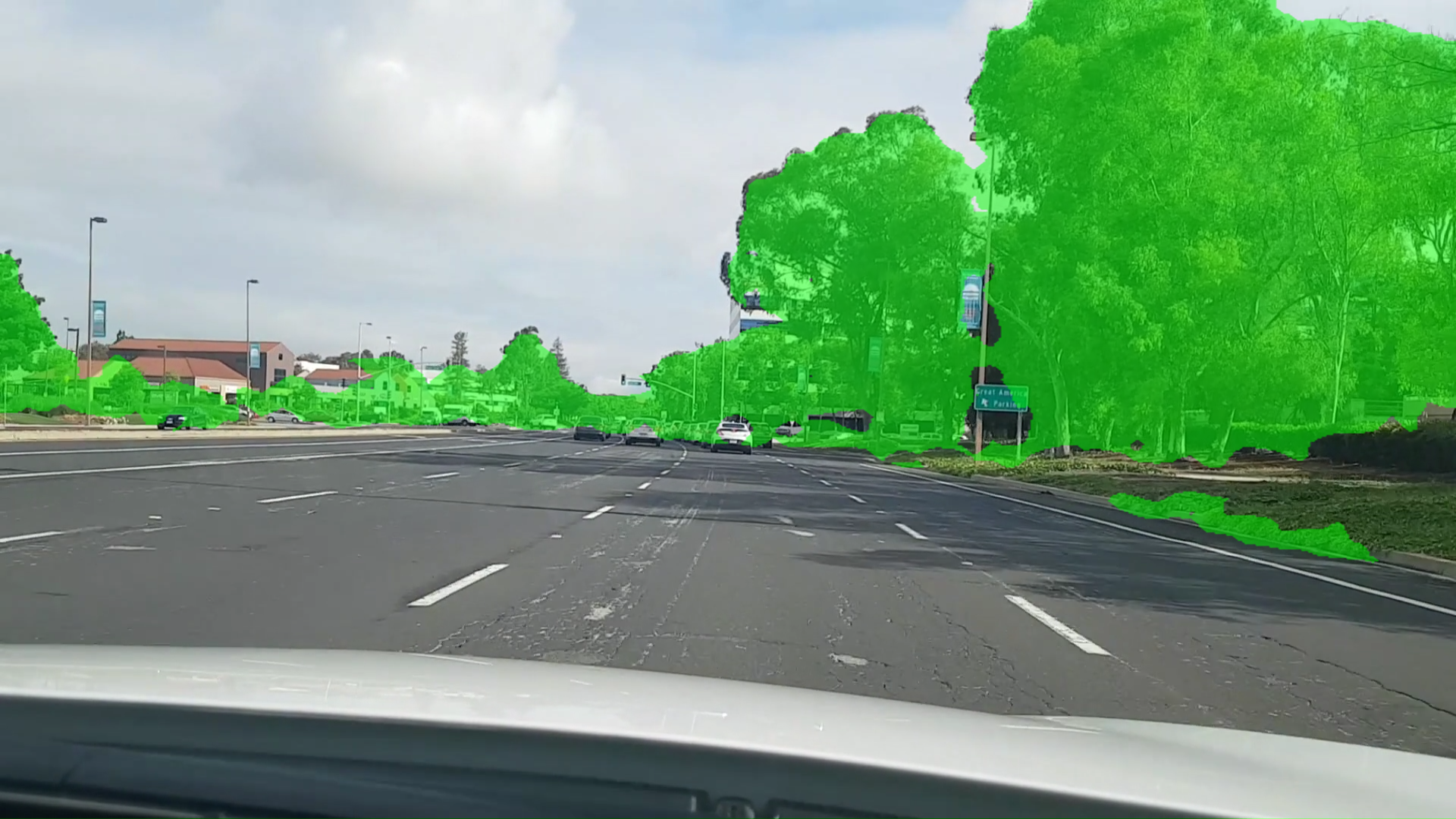}
        \caption{LRASPP ($640\times480$)} 
        \label{fig:pred1}
    \end{subfigure}
    \hfill
    \begin{subfigure}[b]{0.48\columnwidth}
        \centering
        \includegraphics[width=\columnwidth]{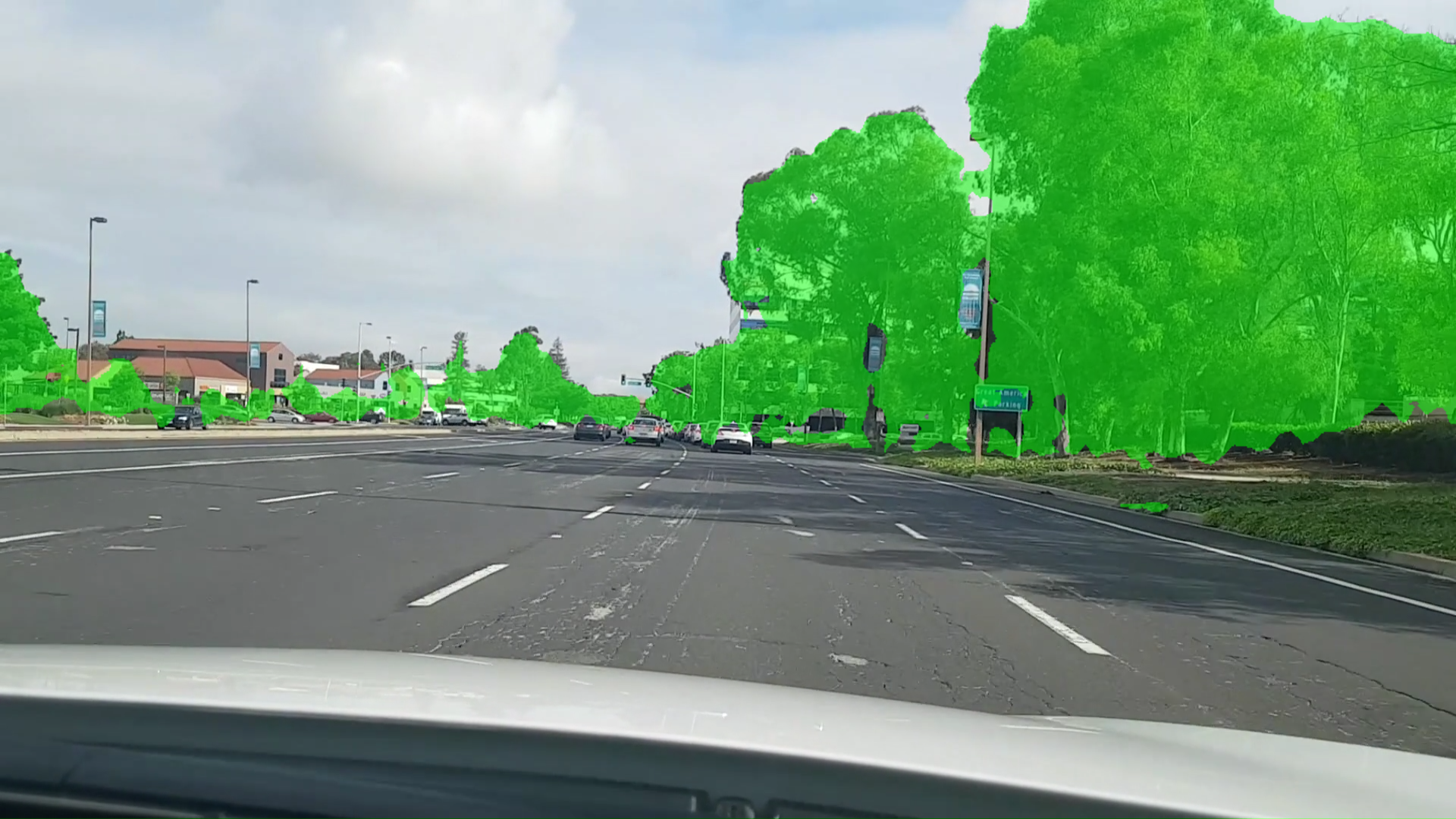}
        \caption{LRASPP ($1024\times512$)}
        \label{fig:pred2}
    \end{subfigure}
    
    \vspace{1em} 
    
    \begin{subfigure}[b]{0.48\columnwidth}
        \centering
        \includegraphics[width=\columnwidth]{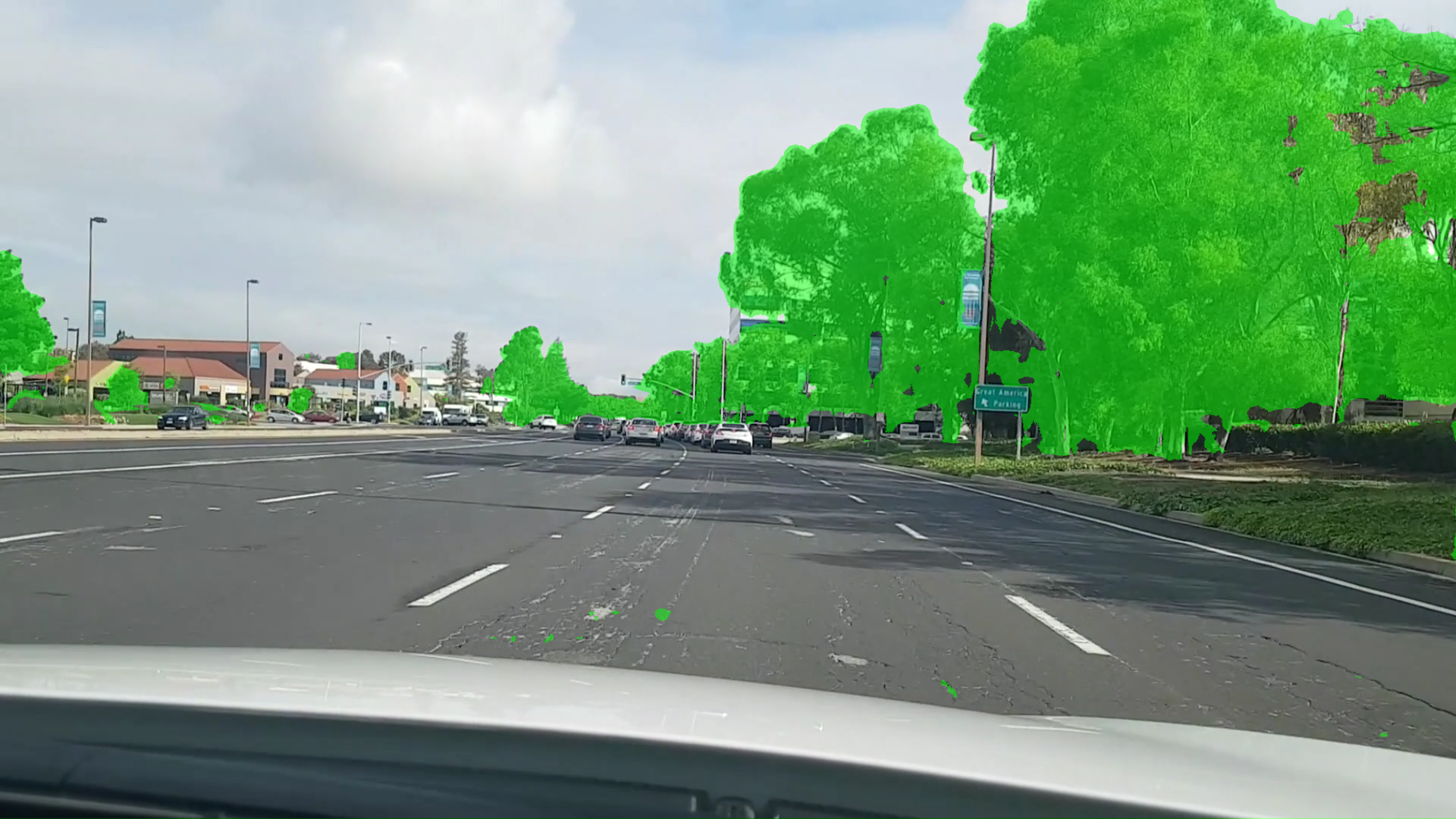}
        \caption{FCN-8 ($1920\times1080$)}
        \label{fig:pred3}
    \end{subfigure}
    \hfill
    \begin{subfigure}[b]{0.48\columnwidth}
        \centering
        \includegraphics[width=\columnwidth]{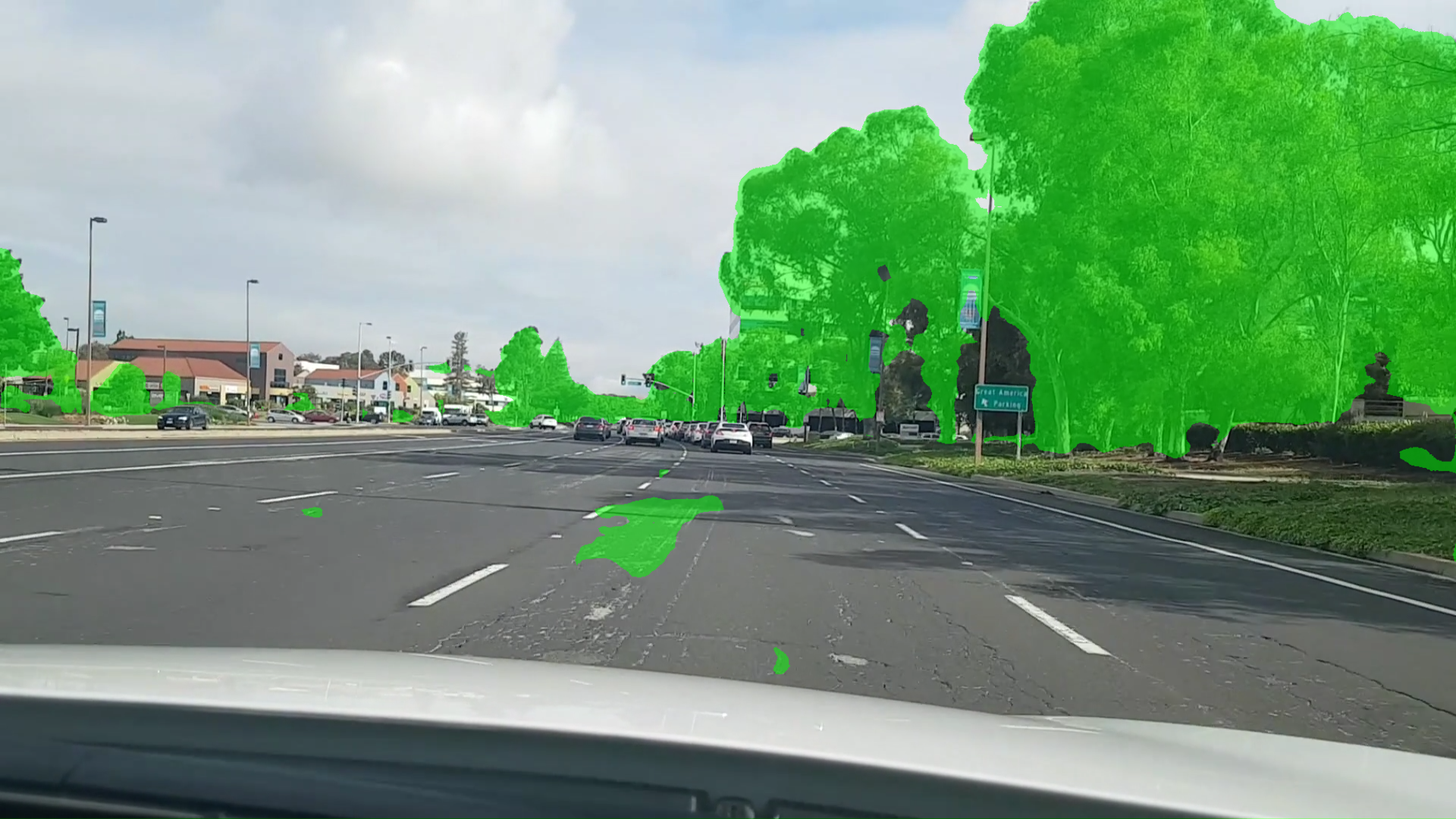}
        \caption{STDC1 ($1920\times1080$)}
        \label{fig:pred4}
    \end{subfigure}
    
    \caption{Qualitative comparison of segmentation results. The top image shows the reference image, while the bottom grid compares the outputs from four different model configurations with input resolution mentioned in (width $\times$ height) format.}
    \label{fig:prediction_collage}
\end{figure}

     

\section{Evaluation}

\subsection{Experiment setup}
The proposed device and library contains commonly available hardware including the compute modules and senors, along with popular AI frameworks for ease of deployment on the edge devices ( Figure~\ref{fig:my_pdf}). The library was developed targeting modularity and low cost hardware. For example, if the user decides to run AI inference without a Neural Processing Unit, the library supports it by using only the Central Processing Unit for inference.

\subsubsection{Compute Hardware} 
\textbf{Raspberry Pi 5} developer board serves as the primary computing platform, featuring a Broadcom BCM2712 quad-core Arm Cortex-A76 processor operating at 2.4GHz. The configuration used in this evaluation study is based on the 8GB RAM variant, equipped with a 128GB SD card for storage and an active cooler to improve heat dissipation. Two USB 3.0 slots enable connection to multispectral cameras.

\textbf{Hailo AI Hat+} is an optional \emph{Neural Processing Unit (NPU)} that accelerates inference and enables higher-accuracy segmentation results. This dedicated hardware expansion 
board is powered by the Hailo-8L neural network accelerator and is designed to provide efficient, low-latency edge AI processing for the Raspberry Pi 5. It supports 13 \emph{Trillion Operations Per Second (TOPS)} for deep-learning inference and connects to the Raspberry Pi board via the 40-Pin GPIO Header and PCIe FPC Cable for high-speed data transfer.

\subsubsection{Cameras and Senors}

\textbf{See3CAM\_CU83 Multispectral Camera} is an 8 MP, RGB-IR, rolling shutter multispectral camera produced by e-con Systems. This USB 3.2 Gen 1 super speed camera features a reversible, plug-and-play Type-C interface. It supports multiple resolutions, with the target configuration capturing in Dual Mode: 1080p RGB and 1080p IR at 15 FPS, operating at 3.07 Watts of power. Images are captured in the ``Y16" format at a resolution of 3120 x 1080, which accommodates both RGB and IR data within a single payload due to the unusually wide width.

\textbf{SEN55-SDN Air Quality Sensor} is an environmental sensor designed for \emph{heating, ventilation, and air conditioning (HVAC)} as well as air quality applications produced by the Sensirion AG. It provides accurate measurement of various environmental parameters, including particulate matter, volatile organic compounds (VOCs), oxidizing gases such as nitrogen oxides (NOx), humidity, and temperature.

\textbf{BME 280:} The BME 280 is a highly accurate, low-power environmental sensor developed by Bosch Sensortec. It measures temperature, humidity, and barometric pressure, and is widely used in IoT devices and wearable technology.

\textbf{Ublox SAM-M8Q GPS Module:} The SAM-M8Q module supports concurrent reception of up to three GNSS systems (GPS, Galileo, and GLONASS), enabling recognition of multiple constellations simultaneously. This capability provides high positioning accuracy, particularly in urban canyon environments or in weak-signal conditions.

\subsubsection{AI framework}
\textbf{Tencent's NCNN} is a high-performance neural network inference framework optimized for deployment on mobile, embedded, and desktop platforms. It operates without third-party runtime dependencies, supports both CPU and Vulkan GPU backends, and includes tools such as pnnx for converting PyTorch and ONNX models to ncnn. This enables efficient deployment of deep learning models on phones, PCs, browsers, and edge devices.

\textbf{Hailo AI:} Hailo devices are supported by an AI Software Suite that enables compilation of deep learning models and implementation of AI applications in production environments. The runtime environment supports Hailo vision processors and facilitates integration and deployment on host processors, including x86 and ARM-based products, when using Hailo AI accelerators. HailoRT is a lightweight runtime library and a highly scalable software platform for deployment on Hailo devices.

\subsubsection{MQTT data transfer}
Sensor data and NDVI values are transmitted to the server via MQTT. MQTT employs a publish/subscribe model, where clients communicate with a broker that serves as a central hub and distributes messages to all subscribed clients. This protocol features a small code footprint and minimal network bandwidth overhead, making it well-suited for battery-operated or resource-constrained environments \cite{9301055}. Each payload contains a unique device ID, sensor readings, and NDVI value. Upon receipt, the server stores these values in a database with the device-id to distinguish between multiple payloads from multiple such devices.


\subsection{Target-Domain Vegetation and NDVI Evaluation}
\label{sec:ndvi_validation}

To evaluate whether the vegetation segmentation models trained on the Cityscapes dataset and the proposed pipeline remain suitable for ground-based NDVI estimation, we performed an additional target domain evaluation using the Freiburg Forest \cite{valada2016deep} and GOOSE datasets \cite{mortimer2024goose}. The Freiburg Forest test set contains 136 RGB-NIR image pairs, while the GOOSE validation set contains 962 RGB-NIR image pairs. The GOOSE validation split was used because ground-truth annotations for the test split are unavailable.

For evaluation, we merged the relevant semantic classes into a single binary vegetation mask. For Freiburg Forest, we used the vegetation class directly. For GOOSE, we combined the classes bush, forest, tree crown, tree trunk, crops, high grass, scenery vegetation, hedge, and tree root into the vegetation class.

For each image, NDVI was computed from the spatially aligned red and near-infrared channels as

\begin{equation}
    \mathrm{NDVI}(x) =
    \frac{I_{\mathrm{NIR}}(x)-I_{\mathrm{R}}(x)}
         {I_{\mathrm{NIR}}(x)+I_{\mathrm{R}}(x)+\epsilon},
\end{equation}

where $x$ denotes a pixel and $\epsilon$ is a small constant used to avoid division by zero.

We evaluated segmentation quality using intersection over union (IoU), Dice coefficient, precision, and recall. In addition, we evaluate the impact of segmentation errors on the downstream NDVI measurement using NDVI-weighted IoU and NDVI-map mean absolute error (MAE). These complementary metrics distinguish geometric segmentation error from errors occurring in spectrally important vegetation regions.

Unlike conventional IoU, where all pixels contribute equally,
NDVI-weighted IoU gives greater contribution to pixels with stronger vegetation-related spectral response. Consequently, errors occurring in spectrally significant vegetation regions have a greater influence on the metric.

Let $P$ and $G$ denote the sets of pixels classified as vegetation in the predicted and ground-truth masks, respectively. The NDVI-weighted IoU is defined as

\begin{equation}
\mathrm{IoU}_{\mathrm{NDVI}} =
\frac{\displaystyle\sum_{x \in P \cap G} w(x)}
     {\displaystyle\sum_{x \in P \cup G} w(x)},
\end{equation}

where $w(x)$ denotes the NDVI-derived weight assigned to pixel $x$
\begin{equation}
w(x) = \max(\mathrm{NDVI}(x),0).
\end{equation}

To measure the spatial difference between the predicted and ground-truth NDVI maps, we compute the mean absolute NDVI error over all pixels belonging to either vegetation region. The NDVI-map MAE is defined as

\begin{equation}
\mathrm{MAE}_{\mathrm{NDVI}} =
\frac{1}{|P \cup G|}
\sum_{x \in P \cup G}
\left|D_{\mathrm{pred}}(x)-D_{\mathrm{gt}}(x)\right|,
\end{equation}

where $D_{\mathrm{pred}}(x)$ and $D_{\mathrm{gt}}(x)$ denote the NDVI values after applying the predicted and ground-truth vegetation masks, respectively. By evaluating over $P \cup G$, the metric accounts for both correctly identified vegetation and errors caused by missed or falsely detected vegetation regions.

\subsection{Results}
\begin{table*}
\vspace{10pt}
    \centering
        \begin{tabular}{@{}l|c|c|c|c|c@{}}
        \toprule
        \textbf{Model} & \textbf{Resolution} & \textbf{Device} & \textbf{Params (M)} & \textbf{Ops (G)} & \textbf{MeanIOU} \\
        \midrule
        LRASPP (MobileNetV3-Large) & $640 \times 480$  & CPU & 3.22 & 2.37 & 46.0 \\
        LRASPP (MobileNetV3-Large) & $1024 \times 512$ & CPU & 3.22 & 4.05 & 52.0 \\
        FCN-8 (ResNet-18) & $1920 \times 1024$ & NPU & 11.20 & 142.82 & 69.2 \\
        STDC-1 & $1920 \times 1024$ & NPU & 8.27 & 126.47 & 73.8 \\
        \bottomrule
    \end{tabular}
    \caption{Model Complexity and Performance Metrics}
    \label{tab:model_metrics}
\end{table*}

\begin{table*}[t]
\begin{tabular}{llcccccc}
\hline
\textbf{Dataset} & \textbf{Model} &
\textbf{IoU $\uparrow$} &
\textbf{Dice $\uparrow$} &
\textbf{Precision $\uparrow$} &
\textbf{Recall $\uparrow$} &
\textbf{NDVI-wIoU $\uparrow$} &
\textbf{NDVI MAE $\downarrow$} \\
\hline

\textbf{Freiburg}
& LRASPP-low
& \textbf{0.599}
& \textbf{0.749}
& 0.722
& 0.770
& \textbf{0.619}
& \textbf{0.149} \\

& STDC1
& 0.587
& 0.739
& 0.682
& \textbf{0.786}
& 0.586
& 0.162 \\

& LRASPP-medium
& 0.501
& 0.668
& \textbf{0.753}
& 0.584
& 0.517
& 0.189 \\

& FCN8
& 0.468
& 0.638
& 0.713
& 0.594
& 0.453
& 0.193 \\
\hline

\textbf{GOOSE}
& LRASPP-medium
& \textbf{0.616}
& \textbf{0.762}
& \textbf{0.717}
& 0.814
& \textbf{0.616}
& \textbf{0.388} \\

& STDC1
& 0.595
& 0.746
& 0.657
& \textbf{0.893}
& 0.596
& 0.395 \\

& LRASPP-low
& 0.567
& 0.723
& 0.665
& 0.793
& 0.567
& 0.431 \\

& FCN8
& 0.516
& 0.681
& 0.647
& 0.729
& 0.516
& 0.477 \\

\hline
\end{tabular}
\centering
\caption{Target-domain vegetation segmentation and NDVI-aware evaluation. Higher values are better for IoU, Dice, precision, recall, and NDVI-weighted IoU, while lower NDVI-map MAE is better.}
\label{tab:target_domain_validation}
\end{table*}


We evaluated our device on three strategies, firstly evaluating the segmentation models, secondly target domain specific segmentation and NDVI-aware evaluation, and finally evaluating the system as a whole. 

Table \ref{tab:model_metrics} represents different semantic segmentation models we evaluated on the Cityscapes dataset. We varied the resolution based on the feasibility of the CPU and NPU hardware. The respective models were chosen with accuracy i.e., \emph{Mean IoU (mIoU)} and \emph{Operations Per Second (OPS)} trade-off and edge feasibility. 
Results from Table \ref{tab:model_metrics} indicates:
\begin{itemize}
    \item MeanIOU (Accuracy): Utilizing the NPU for high-resolution processing ($1920 \times 1024$) results in a substantial improvement in segmentation quality. STDC-1 achieves the highest mIoU score (73.8). In contrast, increasing the input resolution of the lightweight LRASPP model on the CPU results in a modest yet measurable 6-point increase in accuracy.

    \item Params (Memory Footprint): STDC-1 exhibits greater architectural efficiency for edge-level NPU deployment compared to FCN-8. It achieves higher accuracy while requiring approximately 26\% fewer parameters (8.27M versus 11.20M).

    \item Ops (Computational Cost): High-definition, high-accuracy segmentation significantly increases computational demands. Transitioning from a resource-constrained CPU pipeline to an NPU-accelerated pipeline raises the computational workload by a factor of 30 to 60 $\times$, increasing from under 5 GFLOPs to over 126 GFLOPs.
\end{itemize}

Table~\ref{tab:target_domain_validation} presents the target-domain vegetation segmentation and NDVI-aware evaluation results for the Freiburg Forest and GOOSE datasets.
\begin{itemize}
    \item Freiburg Forest: LRASPP-low achieved the highest micro IoU (0.599), Dice coefficient (0.749), NDVI-weighted IoU (0.619), and the lowest NDVI-map MAE (0.149). STDC1 achieved the highest recall (0.786), while LRASPP-medium demonstrated the highest precision (0.753). The NDVI-aware results were consistent with the segmentation trends, suggesting that improved vegetation localization corresponded with enhanced spatial NDVI accuracy.

    \item GOOSE: On the GOOSE validation set, LRASPP-medium achieved the highest micro IoU (0.616), Dice (0.762), and precision (0.717), while STDC1 achieved the highest recall (0.893). The relative segmentation ranking therefore remained consistent across conventional overlap and error-mode metrics.
\end{itemize}

\subsection{System Stress and Stability Evaluation}
\label{sec:stress}

To evaluate sustained operation, GreenEdge was executed continuously for 60~min under four representative configurations: CPU- and NPU-based inference with one and two cameras. The CPU configurations used LRASPP at $640\times480$, whereas the NPU configurations used STDC1 at $1920\times1024$. Therefore, these experiments characterize complete deployment configurations rather than an isolated accelerator speedup. Processing throughput, end-to-end latency, CPU utilization, process memory, CPU temperature, queue occupancy, and frame drops were monitored throughout each run. Each configuration was evaluated and the reported values describe the corresponding 60-min run.

\begin{table*}[t]
\centering
\small
\setlength{\tabcolsep}{4.2pt}
\caption{Sustained GreenEdge performance over 60~min. Aggregate FPS counts processed frames across all active cameras, whereas per-camera FPS reports the throughput of an individual stream.}
\label{tab:stress_results}
\begin{tabular}{lccccccc}
\toprule
Configuration &
Aggregate FPS $\uparrow$ &
P95 Lat. (ms) $\downarrow$ &
Drop (\%) $\downarrow$ &
CPU (\%) $\downarrow$ &
Peak RSS (MB) $\downarrow$ &
Max Temp. ($^\circ$C) $\downarrow$ \\
\midrule
CPU--1C & 5.60 & 254.2 & 0.00 & 58.9 & 364.5 & 80.4 \\
CPU--2C & 5.80 & 704.4 & 0.00 & 62.0 & 405.8 & 83.2 \\
NPU--1C & 6.77 & 271.5 & 0.00 & 28.6 & 376.6 & 73.3 \\
NPU--2C & 9.79 & 716.9 & 1.59 & 46.3 & 1188.7 & 80.4 \\
\bottomrule
\end{tabular}
\end{table*}

\begin{figure*}[t]
\centering
\begin{minipage}[t]{0.49\textwidth}
    \centering
    \includegraphics[width=\linewidth]{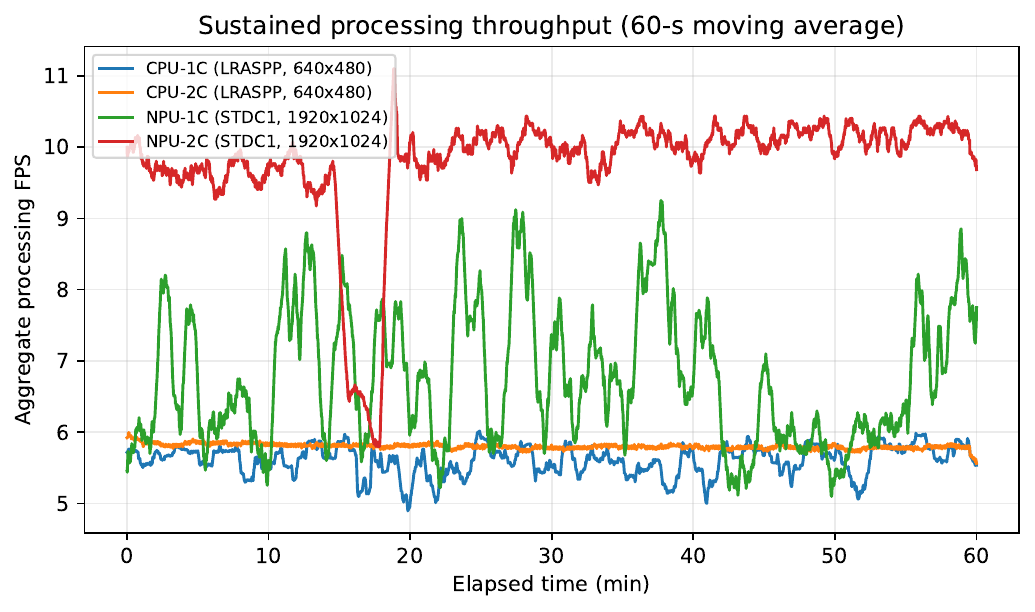}\\
    {\small (a) Aggregate processing throughput}
\end{minipage}
\hfill
\begin{minipage}[t]{0.49\textwidth}
    \centering
    \includegraphics[width=\linewidth]{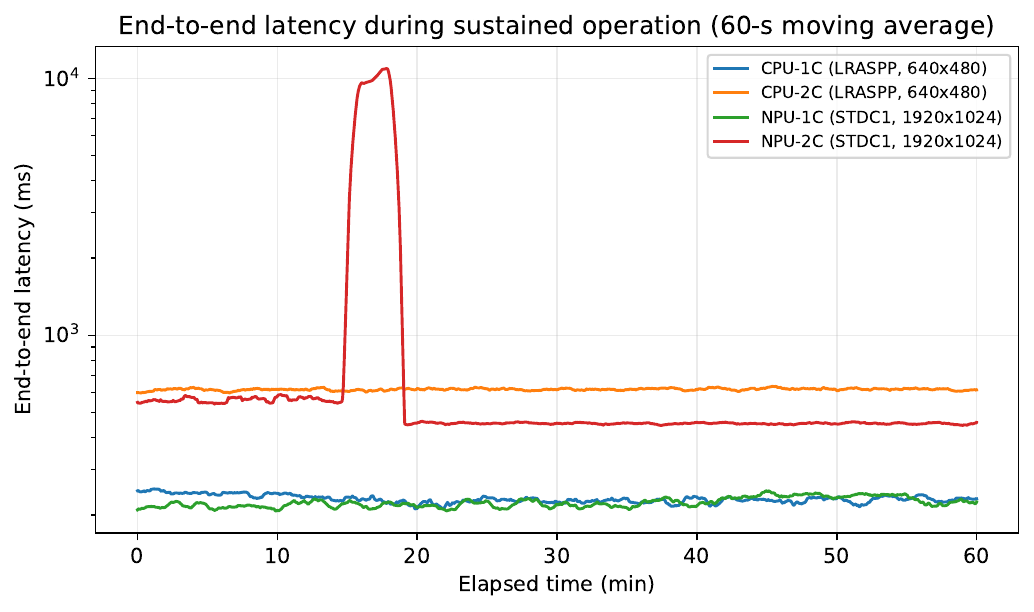}\\
    {\small (b) End-to-end latency}
\end{minipage}

\vspace{1mm}

\begin{minipage}[t]{0.49\textwidth}
    \centering
    \includegraphics[width=\linewidth]{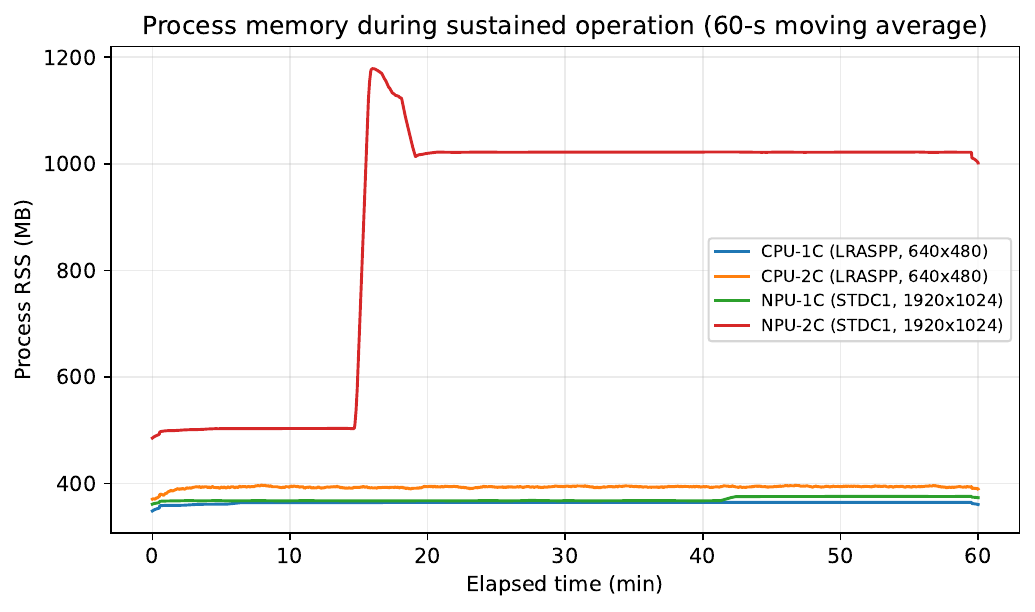}\\
    {\small (c) Process RSS memory}
\end{minipage}
\hfill
\begin{minipage}[t]{0.49\textwidth}
    \centering
    \includegraphics[width=\linewidth]{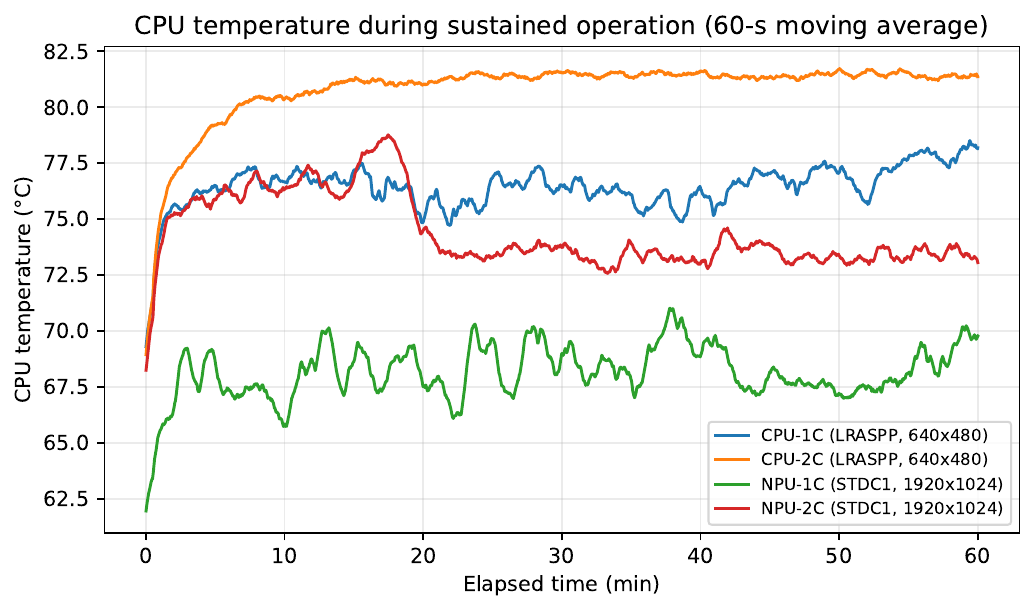}\\
    {\small (d) CPU temperature}
\end{minipage}

\caption{GreenEdge behaviour during 60~min of continuous operation. Curves show 60-s moving averages of approximately 1-Hz monitoring data. For dual-camera operation, processing FPS is the aggregate throughput across both camera streams.}
\label{fig:stress_timeseries}
\end{figure*}

Figure~\ref{fig:stress_timeseries} shows the temporal behaviour of the four configurations. A 60-s moving average is used only for visualization; the values in Table~\ref{tab:stress_results} are computed from the recorded measurements. Processing throughput is measured as the number of frames completing the full camera-to-output pipeline per second. For dual-camera configurations, aggregate FPS represents the combined throughput across both camera streams. End-to-end latency is measured from frame acquisition to completion of segmentation and NDVI processing. We report the median and \textit{95th-percentile (P95) latency}, where P95 denotes the latency below which 95\% of processed frames are completed. Process memory consumption is measured using the \textit{Resident Set Size (RSS}), which represents the physical memory occupied by the GreenEdge process during execution.

\textbf{Throughput and latency:}
All four configurations completed the 60-min experiment without a process crash. CPU--1C and CPU--2C sustained aggregate processing rates of 5.60 and 5.80~FPS, respectively, while NPU--1C and NPU--2C sustained 6.77 and 9.79~FPS. For dual-camera operation under NPU configuration is because of the ability to do batched inferencing, so withing a single cycle two frames can be processed, significantly increasing the FPS. 

\textbf{Frame loss and buffering:}
No explicit frame drops were recorded for CPU--1C, CPU--2C, or NPU--1C. NPU--2C dropped 568 of 35,800 captured frames (1.59\%) during a transient result-queue saturation event. During this interval, the result FIFO reached its 60-frame high-water mark, producing a pronounced latency tail
(P99~=~10.27~s) and increased process memory. The process RSS reached 1.19~GB and subsequently remained at a higher memory plateau, identifying dual-camera NPU buffering and memory management as the principal system-level limitation observed in the stress test.

\textbf{Resource and thermal behaviour:}
Mean CPU utilization was 58.9\% and 62.0\% for CPU--1C and CPU--2C, respectively, compared with 28.6\% and 46.3\% for NPU--1C and NPU--2C. The maximum recorded CPU temperatures were 80.4$^\circ$C, 83.2$^\circ$C, 73.3$^\circ$C, and 80.4$^\circ$C, respectively. No generic Raspberry Pi throttling flag was recorded; however, CPU--2C entered the soft-temperature-limit state during part of the run. These results show that the NPU configurations support higher-resolution inference with lower CPU utilization, while dual-camera operation introduces additional latency and, in the highest-throughput NPU configuration, can expose queue and memory pressure.

\section{Conclusion and Future work}
\vspace{-1mm}
The proposed system introduces a modular Internet of Things (IoT) device and accompanying library designed for researchers, offering a platform that integrates multiple sensors and multi-spectral cameras with on-board inferencing capabilities. Device segmentation remains the primary bottleneck; therefore, performance was systematically evaluated using various lightweight models suitable for edge devices across different resolutions. Results demonstrate that for CPU-only inference, LRASPP at low resolution achieves the highest accuracy and processes frames at an acceptable rate given hardware constraints. When Neural Processing Unit (NPU) acceleration is enabled, larger and more accurate models such as STDC1 and FCN can be utilized at higher resolutions, resulting in faster processing. This configuration substantially improves segmentation quality, increasing the Mean Intersection over Union (MeanIOU) to the 69–74 range.

The segmentation models were further evaluated on the Freiburg Forest and GOOSE datasets to assess their suitability for vegetation monitoring and their impact on downstream NDVI estimation. The results demonstrate that improved vegetation localization corresponds to reduced spatial error in the derived NDVI representation. LRASPP exhibited the strongest overall performance across both datasets, although the optimal input resolution differed by dataset. In contrast, STDC1 consistently achieved the highest recall, reflecting a greater tendency to retain vegetation pixels. The sustained system evaluation further demonstrates the feasibility of GreenEdge for continuous edge operation. All evaluated configurations completed 60~min of uninterrupted execution, while NPU-based configurations supported higher-resolution inference with lower CPU utilization. Dual-camera operation increased end-to-end latency, and the highest-throughput NPU dual-camera configuration exhibited transient queue saturation and increased memory usage. These results highlight the trade-off between processing throughput and system-resource demands and identify queue and memory management as key areas for further optimization.

Further expansion to include additional sensors, such as a thermal camera, could facilitate identification of structural decay in urban greenery and the measurement of water stress \cite{Catena01032008}. Additional field tests are necessary to support seasonality studies and to assess performance across diverse geographical regions. 


\bibliography{ref.bib}
\bibliographystyle{ieeetr}
\end{document}